\PassOptionsToPackage{unicode}{hyperref}
\PassOptionsToPackage{hyphens}{url}
\PassOptionsToPackage{dvipsnames,svgnames,x11names}{xcolor}
\documentclass[
  12pt]{article}

\usepackage{amsmath,amssymb}
\usepackage{iftex}
\ifPDFTeX
  \usepackage[T1]{fontenc}
  \usepackage[utf8]{inputenc}
  \usepackage{textcomp} 
\else 
  \usepackage{unicode-math}
  \defaultfontfeatures{Scale=MatchLowercase}
  \defaultfontfeatures[\rmfamily]{Ligatures=TeX,Scale=1}
\fi
\usepackage{lmodern}
\usepackage{multirow}
\ifPDFTeX\else  
\fi
\IfFileExists{upquote.sty}{\usepackage{upquote}}{}
\IfFileExists{microtype.sty}{
  \usepackage[]{microtype}
  \UseMicrotypeSet[protrusion]{basicmath} 
}{}
\usepackage{xcolor}
\makeatletter
\ifx\paragraph\undefined\else
  \let\oldparagraph\paragraph
  \renewcommand{\paragraph}{
    \@ifstar
      \xxxParagraphStar
      \xxxParagraphNoStar
  }
  \newcommand{\xxxParagraphStar}[1]{\oldparagraph*{#1}\mbox{}}
  \newcommand{\xxxParagraphNoStar}[1]{\oldparagraph{#1}\mbox{}}
\fi
\ifx\subparagraph\undefined\else
  \let\oldsubparagraph\subparagraph
  \renewcommand{\subparagraph}{
    \@ifstar
      \xxxSubParagraphStar
      \xxxSubParagraphNoStar
  }
  \newcommand{\xxxSubParagraphStar}[1]{\oldsubparagraph*{#1}\mbox{}}
  \newcommand{\xxxSubParagraphNoStar}[1]{\oldsubparagraph{#1}\mbox{}}
\fi
\makeatother

\usepackage{longtable,booktabs,array}
\usepackage{calc} 
\usepackage{etoolbox}
\makeatletter
\patchcmd\longtable{\par}{\if@noskipsec\mbox{}\fi\par}{}{}
\makeatother
\IfFileExists{footnotehyper.sty}{\usepackage{footnotehyper}}{\usepackage{footnote}}
\makesavenoteenv{longtable}
\usepackage{graphicx}
\makeatletter
\def\maxwidth{\ifdim\Gin@nat@width>\linewidth\linewidth\else\Gin@nat@width\fi}
\def\maxheight{\ifdim\Gin@nat@height>\textheight\textheight\else\Gin@nat@height\fi}
\makeatother
\setkeys{Gin}{width=\maxwidth,height=\maxheight,keepaspectratio}
\makeatletter
\def\fps@figure{htbp}
\makeatother

\makeatletter
\@ifpackageloaded{caption}{}{\usepackage{caption}}
\AtBeginDocument{%
\ifdefined\contentsname
  \renewcommand*\contentsname{Table of contents}
\else
  \newcommand\contentsname{Table of contents}
\fi
\ifdefined\listfigurename
  \renewcommand*\listfigurename{List of Figures}
\else
  \newcommand\listfigurename{List of Figures}
\fi
\ifdefined\listtablename
  \renewcommand*\listtablename{List of Tables}
\else
  \newcommand\listtablename{List of Tables}
\fi
\ifdefined\figurename
  \renewcommand*\figurename{Figure}
\else
  \newcommand\figurename{Figure}
\fi
\ifdefined\tablename
  \renewcommand*\tablename{Table}
\else
  \newcommand\tablename{Table}
\fi
}
\@ifpackageloaded{float}{}{\usepackage{float}}
\floatstyle{ruled}
\@ifundefined{c@chapter}{\newfloat{codelisting}{h}{lop}}{\newfloat{codelisting}{h}{lop}[chapter]}
\floatname{codelisting}{Listing}

\makeatother
\makeatletter
\@ifpackageloaded{caption}{}{\usepackage{caption}}
\@ifpackageloaded{subcaption}{}{\usepackage{subcaption}}
\makeatother

\ifLuaTeX
  \usepackage{selnolig}  
\fi
\usepackage[]{natbib}
\usepackage{bookmark}
\usepackage{algorithm}
\usepackage{algpseudocode}
\algrenewcommand\algorithmicrequire{\textbf{Input:}}
\algrenewcommand\algorithmicensure{\textbf{Output:}}

\IfFileExists{xurl.sty}{\usepackage{xurl}}{} 
\hypersetup{
  pdftitle={Title},
  pdfauthor={Author 1; Author 2},
  pdfkeywords={3 to 6 keywords, that do not appear in the title},
  colorlinks=true,
  linkcolor={blue},
  filecolor={Maroon},
  citecolor={Blue},
  urlcolor={Blue},
  pdfcreator={LaTeX via pandoc}}

\newcommand{\anon}{1}

\begin{document}

\def\spacingset#1{\renewcommand{\baselinestretch}%
{#1}\small\normalsize} \spacingset{1}


\if1\anon
{
  \title{\bf Quantile-Calibrated Adaptive Fences for Functional Boxplots}
  \author{Jiaxin Lin\\
    School of Statistics, East China Normal University\\
    and \\
    Wenlin Dai \\
    Institute of Statistics and Big Data, Renmin University of China\\
and\\
    Zhou Yu\\
    School of Statistics, East China Normal University
    }
  \maketitle
} \fi

\if0\anon
{
  \bigskip
  \bigskip
  \bigskip
  \begin{center}
    {\LARGE\bf Quantile-Calibrated Adaptive Fences for Functional Boxplots}
  \end{center}
  \medskip
} \fi

\bigskip
\begin{abstract}
The functional boxplot is a standard exploratory tool for functional data analysis, yet its outlier detection relies on a fixed fence coefficient that implicitly equates the envelope of the 50$\%$ deepest curves with exact pointwise quartiles—an assumption that need not hold for functional data—while overlooking the multiplicity burden of dense evaluation grids. To address these issues, we propose a unified, quantile-calibrated adaptive fencing framework. By explicitly mapping the pointwise empirical quantile levels of the central envelope to a standard normal reference model, our method translates any detection criterion governed by a target tail probability (e.g., Tukey, Chauvenet, BH, Holm) into a time-varying coefficient that adaptively tracks the true data spread. Framing pointwise boundary evaluation as a multiple testing problem over the curve–time grid, the framework naturally incorporates established error-control procedures such as the Benjamini–Hochberg adjustment, allowing users to balance detection sensitivity and false-discovery control through a single interpretable calibration. Simulations show that unadjusted calibrations maximize sensitivity under dense contamination while multiplicity-adjusted procedures effectively control false discoveries in sparse settings. An application to phase-wise flight trajectory data further illustrates its practical utility in establishing operational boundaries and reducing spurious anomalies.
\end{abstract}

\noindent%
\vfill

\newpage
\spacingset{1.8} 

\section{Introduction}\label{sec-intro}
Functional data analysis concerns samples in which each observational unit is a continuous function.
Such data arise routinely in fields including meteorology, medicine, biology, and engineering.
Both model-based and exploratory tools are widely used in this domain.
Parametric and semi-parametric approaches are reviewed by \citet{ramsay2005functional}, while nonparametric methodology is developed by \citet{ferraty2006nonparametric}.
Quantile regression provides an alternative modeling approach with broad applications \citep{fitzenberger2022economic}.
Visualization remains an essential component of functional data analysis, as it reveals underlying structures and highlights anomalies with minimal modeling assumptions.

A central exploratory tool in this area is the functional boxplot introduced by \citet{sun2011functional}, mimicking the classical boxplot \citep{tukey1977exploratory}. Based on the center-outward ordering induced by a statistical depth for functional data, the functional boxplot visualizes the envelope of the $50\%$ central region, the median curve, and the maximum non-outlying envelope. In addition, outliers are detected in a functional boxplot by means of implicit boundaries constructed using a rule analogous to that of classical boxplots.

To rank a set of functional data, many functional depths have been proposed, a partial overview of which is given in \citet{gijbels2017general}. The default option used by \citet{sun2011functional} is modified band depth (MBD) \citep{Lopez2009}.
The literature has expanded to projection-based \citep{cuevas2007robust}, spatial \citep{chakraborty2014spatial}, and half-region depths \citep{lopez2011half}.
Recently, \citet{nagy2024depth} showed that integrated depths like MBD can violate the intrinsic graphical interpretation of the central region.
Instead, infimal-type depths \citep{narisetty2016extremal} yield a mathematically coherent boxplot construction.
In this paper, we leverage this geometric alignment by adopting extremal depth (ED) as our foundational ordering mechanism.

The classical functional boxplot typically uses a fixed inflation factor $k$ (also called the fence coefficient in boxplots), most commonly set as $k = 1.5$.
We refer to this convention as the original rule.
This parameter choice is inherited from the classical boxplot, where a fixed coefficient $k$ yields fences that adopt a ``one-size-fits-all'' approach \citep{mcgill1978variations,sim2005outlier}.
Although sample-size adjustments have been proposed in the literature, many of these are difficult to implement \citep{sim2005outlier,banerjee2007simple}, and some lack clear theoretical justification \citep{barbato2011features}.
A recent paper by \citet{lin2025tukey} introduces a new boxplot by combining Tukey's boxplot and Chauvenet's criterion, namely the Chauvenet-type boxplot, where the fence coefficient is determined by exact control of the outside rate per observation. 
This motivates us to reexamine the construction procedure of functional boxplots to potentially improve their performance.

However, a direct transplant of these univariate techniques to functional data is not straightforward.
First, in functional boxplots, the $50\%$ central region is the analog to the “inter-quartile range” (IQR) of a univariate boxplot \citet{sun2011functional}. However, we reveal that the envelope of this central $50\%$ region does not necessarily correspond to the 0.25 and 0.75 quantiles. This implies that we must first determine the specific quantiles corresponding to the central envelope before calibrating the fence coefficient.
Second, the quantiles corresponding to the central envelope vary with both time and sample size, rather than constituting a fixed interval. Consequently, the boundaries must be adjusted to accommodate the local variability across the entire domain.
Third, the discretization of functional data also gives rise to multiplicity issues. If a curve crosses a boundary at any single evaluation time point, it is flagged as an outlier, causing the false positive rate to accumulate as the number of time grid points increases. Furthermore, the boxplot can be viewed as a graphical implementation of a multiple testing procedure \citet{gang2025unifying}. So if we fix the time point, the false positive rate will similarly accumulates as the sample size increases.


To resolve these fundamental challenges, we propose a unified, quantile-calibrated adaptive fencing framework. 
Our methodology directly addresses the geometric and statistical limitations of the classical functional boxplot through two core contributions:

\begin{itemize}
    \item \textbf{Dynamic boundaries via exact quantile calibration:} Overcoming the misconception that the envelope of the $50\%$ central region aligns with exact quartiles, we explicitly compute its pointwise empirical quantile levels and map them to a standard normal reference model. Following a calibration logic similar to \citet{lin2025tukey}, this mapping translates the empirical bounds into a time-varying coefficient $k(t)$. Consequently, the fences dynamically adapt to the local variability of the curves across the entire domain, directly resolving the structural boundary distortions.
    \item \textbf{A unified architecture with embedded multiplicity control:} To curb the inflation of false alarms induced by dense evaluation grids and increasing sample sizes, we frame the pointwise boundary construction as a simultaneous multiple testing problem. Our framework elegantly translates any desired outlier detection criterion---governed by a target tail probability---into the adaptive coefficient $k(t)$. This allows for the seamless integration of both unadjusted marginal criteria (Tukey-type and Chauvenet-type) and rigorous error-control procedures (Holm-type and BH-type), providing statistical validity and scalability across various data scenarios.
\end{itemize}

The remainder of this paper is organized as follows.
Section~\ref{sec-fixed-fences} introduces the necessary notation, reviews the classical functional boxplot, and diagnoses the fundamental limitations of fixed-coefficient fences.
Section~\ref{sec-calibrated-boxplot} presents the proposed unified framework for quantile calibration and details four specific criteria for functional outlier detection.
Section ~\ref{sec-verify} reports the results of two simulation experiments. The first experiment examined the effectiveness of quantile calibration, while the second experiment investigated the effects of grid resolution and sample size on the four criteria under different contamination regimes.
Section~\ref{sec-realdata} applies the proposed framework to analyze phase-wise flight monitoring data.
Section~\ref{sec-conc} concludes the paper with a discussion of the methodology and potential directions for future research.

\section{The fence of functional boxplots}
\label{sec-fixed-fences}

The functional boxplot \citep{sun2011functional} extends the principles of the classical univariate boxplot to cases where observations can be represented as real-valued functions defined on a common domain. 
It operates by ordering curves from the center outward based on a functional depth measure.
Let $\{Y_i(t): t \in \mathcal{T}, i=1,\ldots,n\}$ be a sample of functional observations on a compact interval $\mathcal{T}\subset\mathbb{R}$.
Given a generic depth function $D(\cdot)$, ranking the curves in descending order yields the ordered sample 
\[
Y_{[1]}(t), Y_{[2]}(t), \ldots, Y_{[n]}(t).
\]
A functional boxplot is constructed from three fundamental elements \citep{nagy2024depth}: the median function, the central band (also called box or central region), and the whiskers band.
The sample function with the highest depth, $Y_{[1]}(t)$, serves as the median function.
The central band, defined as the envelope of the $50\%$ central region, bounds the deepest $\lceil n/2\rceil$ curves:
\[
C_{0.5}(t)=\Bigl[\inf(t),\,\sup(t)\Bigr]
=\Bigl[\min_{r\le \lceil n/2\rceil}Y_{[r]}(t),\;
       \max_{r\le \lceil n/2\rceil}Y_{[r]}(t)\Bigr].
\]
This time-varying band serves as the functional analog of the interquartile box, though its boundaries frequently deviate from pointwise quartiles—a characteristic we examine next through empirical quantile diagnostics.

The third element is the whiskers band, obtained by inflating the central band around the median function by a constant factor \citep{nagy2024depth}. 
This band marks outlier functional data; if a function crosses its boundary or lies outside, it is flagged as an outlier.
This exclusion process leaves the maximum non-outlying envelope to define the empirical domain of typical curves \citep{sun2011functional}.
The Original functional boxplot applies the 1.5 times the $50\%$ central region empirical rule \citep{sun2011functional}, defining the lower and upper fences as
\[
\mathrm{LF}(t)=\inf(t)-k\{\sup(t)-\inf(t)\}, \qquad
\mathrm{UF}(t)=\sup(t)+k\{\sup(t)-\inf(t)\},
\]
where $k$ is a constant fence coefficient, conventionally set to $1.5$.

This fixed-coefficient rule implicitly assumes that the functional central envelope acts as a stable quantile reference, tacitly equating $\inf(t)$ and $\sup(t)$ with the $0.25$ and $0.75$ pointwise quantiles across all time grids and sample sizes.
Functional data rarely satisfy this structural stability.
To evaluate this assumption, we compute the empirical quantile levels of the central envelope's boundaries at each time point:
\[
p_{\inf}(t)=\frac{1}{n}\sum_{i=1}^n \mathbb{I}\{Y_i(t)\le \inf(t)\}, \qquad
p_{\sup}(t)=\frac{1}{n}\sum_{i=1}^n \mathbb{I}\{Y_i(t)\le \sup(t)\}.
\]

\begin{figure}[H]
\centering
\includegraphics[width=\textwidth]{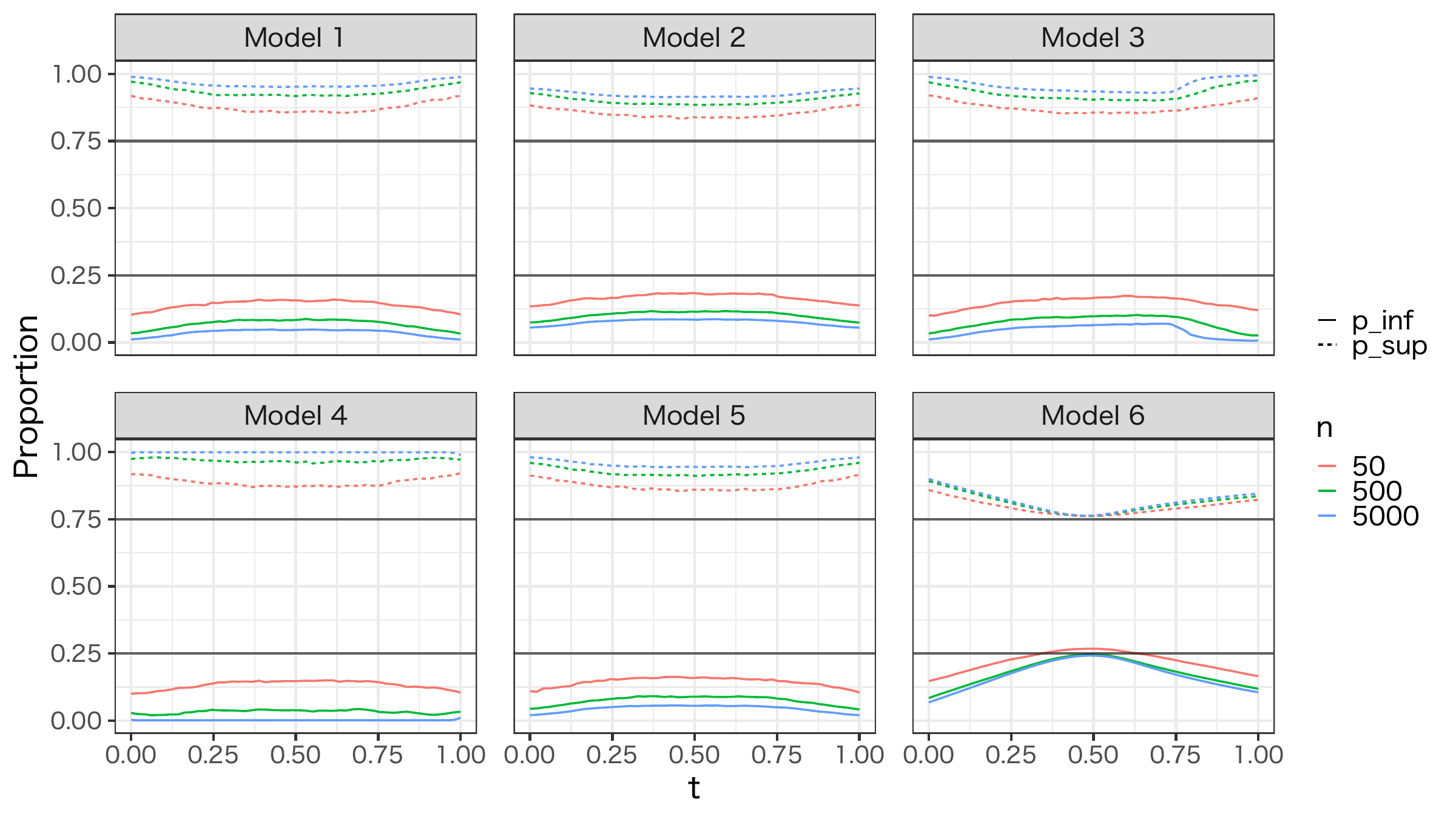}
\caption{Mean empirical quantile levels $p_{\inf}(t)$ and $p_{\sup}(t)$ of the $50\%$ central envelope under modified band depth across selected models and sample sizes. {\color{blue} Use a larger font size.}}
\label{fig:pinf-psup-MBD-mean}
\end{figure}

Figure~\ref{fig:pinf-psup-MBD-mean} plots the mean curves of $p_{\inf}(t)$ and $p_{\sup}(t)$ across 200 replicates for each model and sample size $n$ discussed in Section~\ref{sec-verify}.
Modified band depth is used here to match the original construction of \citet{sun2011functional}, whereas all subsequent methodology and experiments use extremal depth.

Three stable patterns emerge from this diagnostic figure.
First, the values of $p_{\inf}(t)$ and $p_{\sup}(t)$ deviate significantly from $0.25$ and $0.75$, showing that the envelope lacks a pointwise quartile interpretation.
Second, both quantile levels vary with time, indicating that the empirical quantile levels of the boundaries fluctuate across the domain. A single global fence coefficient $k$ cannot represent fluctuation uniformly in time.
Finally, both quantile levels also exhibit a dependence on the sample size $n$. Because the central envelope is a global object constructed from entire curves, its pointwise boundaries inevitably inflate as the sample size increases. Consequently, the fence coefficient $k$ should adapt to the sample size $n$, akin to the Chauvenet-type calibration \citep{lin2025tukey}, rather than remaining a static constant.

These findings expose the fundamental limitation of using a fixed-$k$ for constructing functional fences, as the $50\%$ central envelope fails to provide a consistent quantile benchmark.
This limitation motivates the development of calibrated fences that explicitly reconstruct this quantile-to-boundary mapping before defining outlier thresholds.

\section{Quantile-calibrated functional boxplots}
\label{sec-calibrated-boxplot}

\subsection{A unified framework for fence calibration}
\label{subsec-unified-framework}

To formulate the calibration framework, we consider the functional observations at a fixed time point $t \in \mathcal{T}$, which represents a cross-sectional slice of the data. 
For ease of presentation, we assume that the bulk of the non-outlying data follows a normal distribution at each design point.
This standard assumption provides a theoretical reference scale to calibrate the fence coefficient, while the specific calibrations for non-normal or heavy-tailed processes are left for future research. For notational simplicity, we suppress the time index $t$ in the following cross-sectional derivation.

Let $Q_{\inf}$ and $Q_{\sup}$ represent the lower and upper boundaries of the central region for the given slice, and let $CR=Q_{\sup}-Q_{\inf}$ denote the center range.
The lower and upper fences are defined as
\[
\mathrm{LF}=Q_{\inf}-k\cdot CR,\qquad
\mathrm{UF}=Q_{\sup}+k\cdot CR,
\]
where $k>0$ is a coefficient that requires calibration.

We first compute the empirical quantile levels of these boundaries.
Let $p_{\inf}$ and $p_{\sup}$ denote the empirical cross-sectional quantile levels, defined as the proportion of observations falling below $Q_{\inf}$ and $Q_{\sup}$:
\[
p_{\inf}=\frac{1}{n}\sum_{i=1}^n \mathbb{I}\{Y_i \le Q_{\inf}\},\qquad
p_{\sup}=\frac{1}{n}\sum_{i=1}^n \mathbb{I}\{Y_i \le Q_{\sup}\}.
\]
These empirical quantile levels are determined by the data and typically deviate from the theoretical quartiles of $0.25$ and $0.75$.

\begin{figure}[H]
\centering
\includegraphics[width=0.7\textwidth]{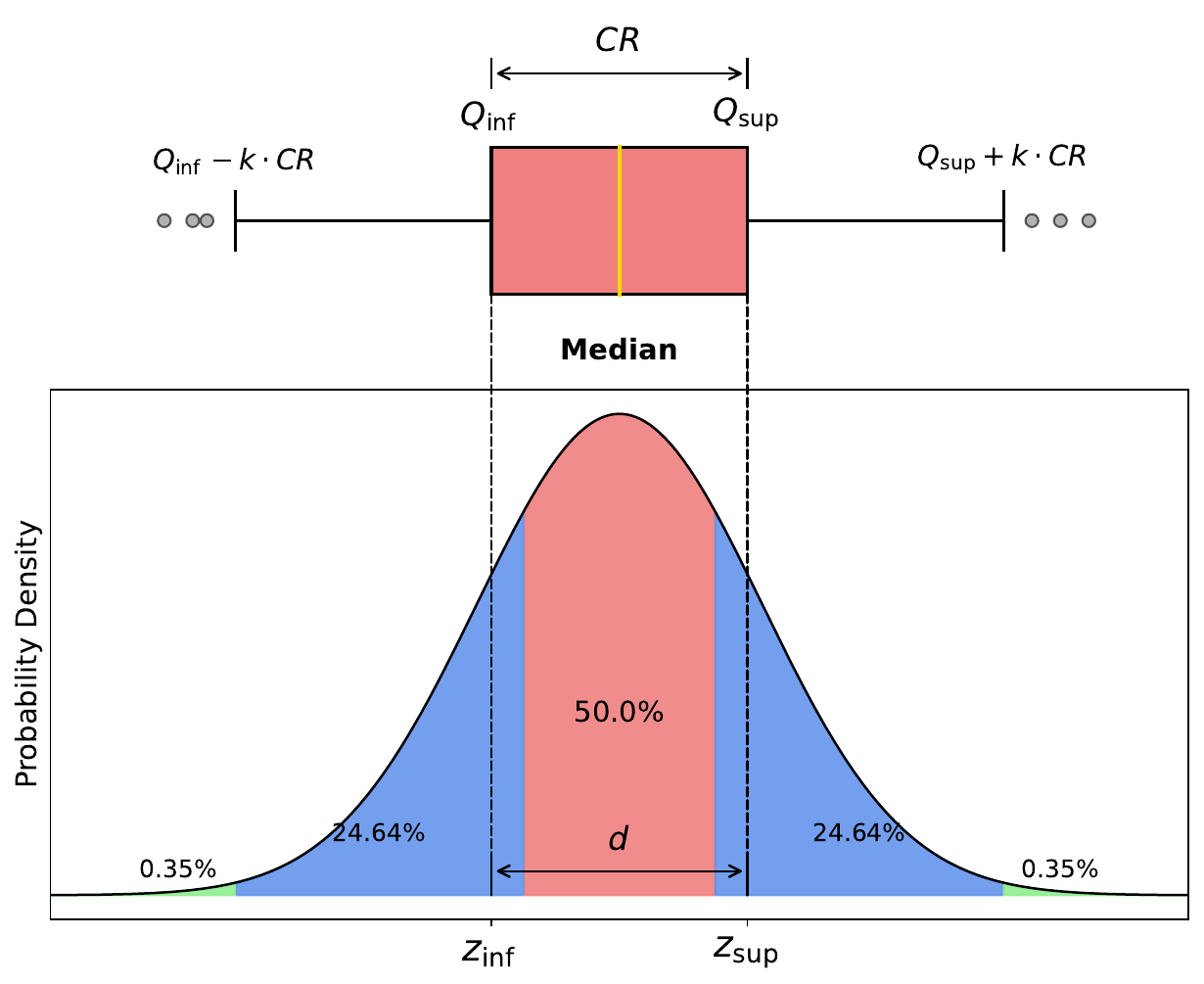}
\caption{Pointwise mapping between central region boundaries and quantiles of the standard normal distribution}
\label{fig:normal-quantile-map}
\end{figure}

Mapping these empirical quantile levels to the standard normal scale yields
\[
z_{\inf}=\Phi^{-1}(p_{\inf}),\qquad
z_{\sup}=\Phi^{-1}(p_{\sup}),
\]
and the corresponding normal quantile distance is defined as
\[
d=z_{\sup}-z_{\inf}\;>\;0.
\]
Under a standard normal distribution, it is expected that $p_{\inf}+p_{\sup}\approx 1$, which implies $z_{\inf}\approx -z_{\sup}$.
We use the exact distance $d$ to preserve the exact empirical correspondence.

In the classical univariate setting, the location $\mu$ and scale $\sigma$ of normal data are robustly estimated using the midhinge $(Q_1+Q_3)/2$ and the standardized interquartile range $(Q_3-Q_1)/1.35$, respectively \citep{tukey1977exploratory, chandler2019cochrane}.
Generalizing this robust estimation principle to our functional framework, we parameterize the pointwise normal working model by aligning the mean $\hat{\mu}$ and standard deviation $\hat{\sigma}$ with the empirical envelope and the exact quantile distance $d$ via
\[
\hat{\mu}\approx\frac{Q_{\inf}+Q_{\sup}}{2},\qquad
\hat{\sigma}\approx\frac{Q_{\sup}-Q_{\inf}}{d}.
\]
This parameterization is mathematically equivalent to expressing the boundaries as
\[
Q_{\inf}\approx\hat{\mu}-\frac{d}{2}\hat{\sigma},\qquad
Q_{\sup}\approx\hat{\mu}+\frac{d}{2}\hat{\sigma}.
\]
Substituting these robust estimates into the definitions of the fences yields
\[
\mathrm{LF}=\hat{\mu}-\left(kd+\frac{d}{2}\right)\hat{\sigma},\qquad
\mathrm{UF}=\hat{\mu}+\left(kd+\frac{d}{2}\right)\hat{\sigma}.
\]
we apply the upper $m$ quantile of the standard normal distribution, i.e. $z_m=\Phi^{-1}(1-m)$, as the threshold for labeling anomalous observations. This leads to
\[
kd+\frac{d}{2}=\Phi^{-1}(1-m).
\]
Solving this equation provides the calibrated coefficient
\[
k=\frac{\Phi^{-1}(1-m)}{d}-\frac{1}{2}.
\]
Applying this calibration procedure pointwise over the entire temporal domain $t\in\mathcal{T}$ yields the time-varying normal quantile distance $d(t)=z_{\sup}(t)-z_{\inf}(t)$ and the adaptive coefficient
\[
k(t)=\frac{\Phi^{-1}(1-m)}{d(t)}-\frac{1}{2}.
\]
The quantile-calibrated adaptive fences are formulated as
\[
\mathrm{LF}(t)=\inf(t)-k(t)\{\sup(t)-\inf(t)\},\qquad
\mathrm{UF}(t)=\sup(t)+k(t)\{\sup(t)-\inf(t)\}.
\]
This quantile-calibrated formulation provides a unified, extensible framework for functional outlier detection. 
The magnitude of $k(t)$ is jointly governed by the target upper-tail proportion $m$ and the local distance $d(t)$. 
The parameter $m$ dictates the global aggressiveness of the fences. This flexibility empowers future researchers to develop novel detection criteria by simply proposing alternative specifications for $m$. 
For any given $m$, the temporal variation of $k(t)$ is driven entirely by $d(t)$. This serves as a data-driven correction to the fixed-$k$ rule.

\subsection{Four specific criteria for functional outlier detection}
\label{subsec-four-criteria}

Within our unified framework, different outlier detection criteria correspond to specific choices of the upper-tail proportion $m$. 
We specify four methods applicable to various data scenarios: the Tukey, Chauvenet, BH, and Holm criteria. 
The first two operate marginally. The latter two explicitly adjust for multiplicity over the discrete evaluation grid.

The first two criteria set $m$ to predetermined marginal values, serving as baseline reference thresholds:
\begin{enumerate}
    \item \textit{Tukey-type calibration} sets $m_{\text{tukey}}=0.0035$. \citet{lin2025tukey} demonstrated that the fences of Tukey’s boxplot can be represented via the sample mean $\bar{X}$ and standard deviation $S$ as $\mathrm{LF} = \bar{X} - (1.35k + 0.675)S$ and $\mathrm{UF} = \bar{X} + (1.35k + 0.675)S$. Substituting the classical fixed coefficient $k =1.5$ yields a $2.7$-sigma rule ($1.35 \times 1.5 + 0.675 = 2.7$). Because $\Phi^{-1}(1-0.0035) \approx 2.7$, setting $m=0.0035$ explicitly embeds this $2.7$-sigma equivalence into our framework. If the empirical distance $d(t)$ matches the normal interquartile distance ($1.35$), the formula strictly reduces to $k(t)=1.5$.
    \item \textit{Chauvenet-type calibration} sets $m_{\text{chau}}=0.25/n$. Inspired by Chauvenet's criterion \citep{lin2025tukey}, this proportion targets a constant expected number of extreme events. Under a fixed-$k$ rule, the expected number of false outliers grows linearly with the sample size $n$. By setting $m=0.25/n$, the numerator $\Phi^{-1}(1-m)$ increases as $n$ grows. This forces the adaptive coefficient $k(t)$ to expand, effectively neutralizing the structural inflation of false discoveries in large datasets.
\end{enumerate}

The remaining two criteria address discretization artifacts. Functional data reside on a continuum but are evaluated on a discrete grid of $p$ points, $\{t_1,\ldots,t_p\}$.
A curve is flagged if it crosses a fence at any point. Thus, increasing the resolution $p$ structurally inflates the false alarm rate.

\citet{gang2025unifying} reframed the univariate boxplot as a multiple testing problem over $n$ observations. We extend this perspective to the functional domain. 
Instead of testing $n$ points at a single time slice, we pool the evaluations across all curves and time points. 
This yields $N=np$ simultaneous hypotheses. 
Here, $Y_i(t_j)$ represents the observation of the $i$-th sample curve ($i=1,\ldots,n$) at the $j$-th time point ($j=1,\ldots,p$). 
Let $H_{ij}$ denote the null hypothesis that $Y_i(t_j)$ is not an outlier, meaning it is consistent with the central majority at time $t_j$.

Using the robust estimates $\hat{\mu}(t_j)$ and $\hat{\sigma}(t_j)$ from Section~\ref{subsec-unified-framework}, we compute a standardized score and a two-sided p-value for each pair $(i,j)$:
\[
Z_{ij}=\frac{Y_i(t_j)-\hat{\mu}(t_j)}{\hat{\sigma}(t_j)},
\qquad
p_{ij}=2\{1-\Phi(|Z_{ij}|)\}.
\]
This transforms the $N$ raw observations into a standardized set of $N$ p-values. 
We then apply established p-value-based multiple testing procedures to this pooled set at a nominal significance level $\alpha$.

The chosen procedure yields an adjusted significance threshold $p^\star$. Any hypothesis $H_{ij}$ with $p_{ij} \le p^\star$ is rejected. 
To map this two-sided testing threshold back to our single-tail framework, we define the adjusted tail proportion as $m^\star = p^\star/2$.
This yields two data-driven criteria:
\begin{enumerate}
    \setcounter{enumi}{2}
    \item \textit{Holm-type calibration} applies the Holm procedure \citep{holm1979simple} to control the family-wise error rate (FWER). It sets $m_{\text{holm}} = p^\star_{\text{holm}}/2$.
    \item \textit{BH-type calibration} applies the Benjamini-Hochberg procedure \citep{benjamini1995controlling} to control the false discovery rate (FDR). It sets $m_{\text{BH}} = p^\star_{\text{BH}}/2$.
\end{enumerate}

Substituting any $m\in\{m_{\text{tukey}},m_{\text{chau}},m_{\text{holm}},m_{\text{BH}}\}$ into the unified equation yields the specific functional fences.

\begin{figure}[H]
\centering
\includegraphics[width=\textwidth]{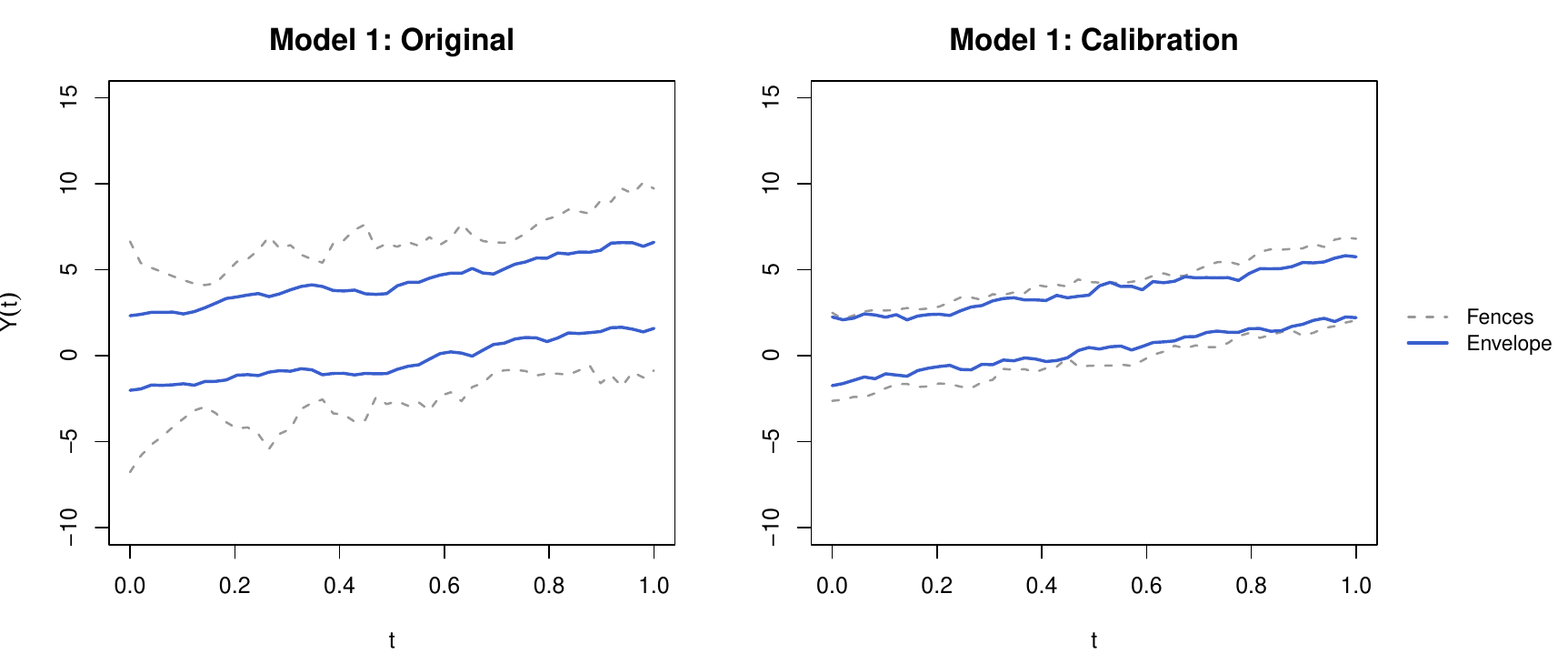}
\caption{Comparison of the alignment between computed functional fences and the actual envelope of non-outlying curves under Model~1 without contamination. Left: The original functional boxplot ($k=1.5$). Right: The Tukey-type calibrated functional boxplot.}
\label{fig:model1-fence-envelope}
\end{figure}

By reconstructing this true quantile-to-boundary mapping, the calibrated fences provide a precise geometric boundary for functional outlier detection. Figure~\ref{fig:model1-fence-envelope} contrasts the original and calibrated methods by illustrating the alignment between their computed fences (gray dashed curves) and the actual envelope of non-outlying curves (solid blue curves) under Model~1 (without contamination).
Standard functional boxplots typically display only the outermost non-outlying curves as visual whiskers. 
Explicitly visualizing the underlying computed boundaries clarifies the detection mechanism.

Under the original fixed-$k$ rule ($k=1.5$), the computed fences exhibit substantial separation from the maximal and minimal non-outlying curves.
These overly wide boundaries fail to reflect the true geometric extent of the data.
In contrast, the Tukey-type calibrated fences closely adhere to the empirical envelope.
This tight alignment confirms the core advantage of our framework: 
we explicitly recalibrate the actual quantile levels of the $50\%$ central region rather than incorrectly assuming they represent exact pointwise quartiles, which the fixed-$k$ rule fails to capture.

To operationalize this unified framework, Algorithm~\ref{alg:qcfb} summarizes the complete computational workflow of the Quantile-Calibrated Functional Boxplot (QCFB). 

\begin{algorithm}[H]
\small 
\caption{Quantile-Calibrated Functional Boxplot (QCFB)}
\label{alg:qcfb}
\begin{algorithmic}[1]
\Require Data $\mathbf{Y}_{n \times p}$, depth method, calibration rule (Tukey-type, Chauvenet-type, Holm-type, BH-type), nominal level $\alpha$.
\Ensure Outlier set $\mathcal{O}$, dynamic fences $F_{\text{upper}}(t)$ and $F_{\text{lower}}(t)$.

\State \textbf{Step 1: Curve Ordering.} Compute functional depth $D(\mathbf{Y}_i)$ for $i = 1, \dots, n$ and sort in descending order to obtain $\mathbf{Y}_{(1)}, \dots, \mathbf{Y}_{(n)}$.

\State \textbf{Step 2: Central Envelope.} Extract the 50\% central region $\mathcal{C} = \{\mathbf{Y}_{(1)}, \dots, \mathbf{Y}_{(\lceil 0.5n \rceil)}\}$.
\State Compute the central envelope's boundaries: $\inf(t) = \min_{\mathbf{Y}_i \in \mathcal{C}} Y_i(t)$ and $\sup(t) = \max_{\mathbf{Y}_i \in \mathcal{C}} Y_i(t)$.

\State \textbf{Step 3: Reference Mapping.} For each time point $t = 1, \dots, p$:
\State \quad Calculate empirical quantile levels: $p_{\inf}(t) = \frac{1}{n}\sum_{i=1}^n \mathbb{I}(Y_i(t) \le \inf(t))$ and $p_{\sup}(t) = \frac{1}{n}\sum_{i=1}^n \mathbb{I}(Y_i(t) \le \sup(t))$.
\State \quad Compute reference distance: $d(t) = |\Phi^{-1}(p_{\sup}(t)) - \Phi^{-1}(p_{\inf}(t))|$.

\State \textbf{Step 4: Target Tail Probability Determination.}
\If{calibration rule is Tukey-type} 
    \State $m^* \gets 0.0035$
\ElsIf{calibration rule is Chauvenet-type} 
    \State $m^* \gets 0.25 / n$
\ElsIf{calibration rule is Holm-type or BH-type}
    \State Conduct $N = np$ simultaneous pointwise tests based on the derived $Z$-scores.
    \State Let $\mathcal{R}$ be the rejection set after Holm or BH adjustment at level $\alpha$.
    \State If $\mathcal{R} \neq \emptyset$, set $m^* \gets \max_{j \in \mathcal{R}} \{p_j\} / 2$; otherwise, set $m^* \gets 0$.
\EndIf

\State \textbf{Step 5: Dynamic Fences and Outlier Labeling.} Compute $k(t) = \Phi^{-1}(1 - m^*) / d(t) - 0.5$.
\State Construct fences: $F_{\text{upper/lower}}(t) = \sup/\inf(t) \pm k(t)(\sup(t) - \inf(t))$.
\State Flag outliers: $\mathcal{O} \gets \{i \mid \exists t \text{ such that } Y_i(t) > F_{\text{upper}}(t) \text{ or } Y_i(t) < F_{\text{lower}}(t)\}$.
\end{algorithmic}
\end{algorithm}

\section{Simulation Studies}
\label{sec-verify}

This section evaluates the empirical performance of the proposed quantile-calibrated adaptive fencing framework through controlled Monte Carlo simulations. 
We design two comprehensive experiments to sequentially validate the geometric and statistical advantages of the methodology.

Experiment~1 isolates the core geometric effect of quantile calibration. 
It compares the original fixed-$k$ baseline with the Tukey-type calibration to demonstrate how dynamic boundaries recover outlier detection sensitivity across diverse contamination models.

Experiment~2 investigates the scalability and robustness of the complete framework by evaluating all four proposed variants (Tukey-type, Chauvenet-type, Holm-type, and BH-type). 
By systematically varying the sample size $n$, the grid resolution $p$, and the contamination density, it clarifies the precise conditions under which explicit multiplicity control becomes indispensable.

We generate functional observations using six data generation models that cover common magnitude and shape contamination types.
The model structures are similar to those of \citet{sun2011functional}, but we use different parameter values to suit our diagnostic objectives.
Observations are generated on the domain $\mathcal{T}=[0,1]$, except for Model~6, which uses the extended domain $\mathcal{T}=[0,2\pi]$.
To represent discrete measurements, each curve is evaluated on a grid of $p$ equally spaced time points across its respective domain.

For Models~1 through 5, the uncontaminated base process is defined as
\[
X_i(t)=g(t)+e_i(t), \qquad g(t)=4t,
\]
where $\{e_i(t)\}$ represent independent zero-mean Gaussian processes with the covariance function
\[
\gamma(s,t)=\exp\{-|t-s|\}.
\]
We formalize the contamination architecture using three structural parameters: $q$ represents the contamination probability ($c_i \sim \mathrm{Bernoulli}(q)$), $K>0$ controls the contamination magnitude, and $\sigma_i \in \{-1,1\}$ is a random sign drawn with equal probability. 
Specific parameter values are detailed in the respective experiment settings.

The six data generation models are structured as follows.
Model~1 is a clean setting without contamination, where the observed curves are $Y_i(t)=X_i(t)$.
Models~2 through 4 introduce magnitude outliers.
Model~2 introduces symmetric contamination of a global magnitude, defined as $Y_i(t)=X_i(t)+c_i\sigma_iK$.
Model~3 incorporates contamination of a partial magnitude; for this model, we draw a random start time $T_i\sim\mathrm{Unif}(0,1)$ and set $Y_i(t)=X_i(t)+c_i\sigma_iK\,\mathbb{I}(t\ge T_i)$.
Model~4 simulates a local peak contamination, where we fix a window length $\ell\in(0,1)$, draw a starting point $T_i\sim\mathrm{Unif}(0,1-\ell)$, and set $Y_i(t)=X_i(t)+c_i\sigma_iK\,\mathbb{I}(T_i\le t\le T_i+\ell)$.

Models~5 and 6 introduce shape outliers.
Model~5 alters the covariance structure of the curves.
Given a generalized covariance function $\gamma_{k,c,\mu}(s,t)=k\exp\{-c|t-s|^\mu\}$, we generate the base process $X_i$ using parameters $(k,c,\mu)=(1,1,1)$ and the contaminating process $Z_i$ using $(k,c,\mu)=(4,1,0.2)$.
The observed curves are generated as $Y_i(t)=(1-c_i)X_i(t)+c_iZ_i(t)$.
Model~6 introduces an oscillatory shape contamination based on harmonic signals.
The observations are generated as
\[
Y_i(t)=(1-c_i)\{a_{1i}\sin(t)+a_{2i}\cos(t)\}+c_i\{b_{1i}\sin(t)+b_{2i}\cos(t)\},
\]
where the coefficients are drawn independently and identically as $a_{1i},a_{2i}\stackrel{\text{i.i.d.}}{\sim}\mathrm{Unif}(0,0.05)$ and $b_{1i},b_{2i}\stackrel{\text{i.i.d.}}{\sim}\mathrm{Unif}(0.06,0.11)$.

As established, we adopt extremal depth (ED) \citep{narisetty2016extremal} for all ordering, as its pointwise evaluation naturally aligns with our pointwise fence-crossing decision rule.
To comprehensively evaluate detection performance across $200$ Monte Carlo replications, we report three curve-level metrics. 
Specifically, we compute $p_c$, the detection rate (the number of correctly detected outlying curves divided by the total number of truly outlying curves), and $p_f$, the false positive rate (the number of falsely detected outlying curves divided by the total number of non-outlying curves). 
To summarize the overall detection accuracy and strictly penalize false alarms when actual outliers are sparse, we report the standard $F_1$ score, formulated algebraically as the harmonic mean of the detection rate and the precision (the proportion of true outliers among all flagged curves). 
For all metrics, we report the empirical means with standard deviations in parentheses.

\subsection{Experiment 1: Calibrated fences versus fixed fences}
\label{subsec-exp1}

Experiment~1 isolates the core effect of quantile calibration.
We compare the original functional boxplot, which uses a fixed coefficient $k=1.5$, with our baseline Tukey-type calibrated variant.
For this initial comparison, no multiplicity correction is applied.
Models~2 through 6 represent contaminated settings.
We set the parameters to $q=0.1$, $K=4$, $\ell=0.06$, $n=100$, and $p=50$.

Table~\ref{tab:exp1-f1_pc} shows that quantile calibration resolves the severe under-detection issue of the original method.
Across all contaminated scenarios (Models~2 through 6), the original method exhibits consistently poor detection rates $p_c$, dropping to $22.29\%$ and $23.18\%$ for covariance (Model~5) and local peak (Model~4) contaminations.
In contrast, the calibrated method maintains high detection rates exceeding $92\%$ across all models.
This advantage in sensitivity translates directly into substantially higher $F_1$ scores. 
It demonstrates that quantile calibration provides a vastly superior detection balance compared to the fixed-fence baseline.

\begin{table}[H]
\centering
\caption{Comparison of mean $F_1$ score and detection rate $p_c$ between the original and calibrated methods across contaminated models (standard deviations in parentheses, in \%)}
\label{tab:exp1-f1_pc}
\setlength{\tabcolsep}{4pt}
\renewcommand{\arraystretch}{1.15}
\begin{tabular}{lccccc}
\toprule
 & Model 2 & Model 3 & Model 4 & Model 5 & Model 6 \\
\midrule
$F_1$\\
Original       & 67.66 (18.13) & 46.76 (21.58) & 35.06 (20.15) & 34.22 (18.66) & 56.45 (29.58) \\
Calibration    & 88.84 (9.91)  & 79.98 (10.77) & 73.87 (11.15) & 80.02 (9.68)  & 94.67 (16.29) \\
\midrule
$p_c$\\
Original       & 53.85 (20.10) & 33.16 (18.94) & 23.18 (15.53) & 22.29 (14.52) & 45.09 (28.69) \\
Calibration    & 97.07 (6.18)  & 92.97 (9.11)  & 93.98 (8.48)  & 96.01 (6.91)  & 92.97 (19.08) \\
\bottomrule
\end{tabular}
\end{table}

Table~\ref{tab:exp1-pf} indicates the inherent cost of this increased sensitivity.
The calibrated method introduces a non-negligible false positive rate $p_f$.
It peaks at $6.64\%$ in the clean setting (Model~1) and remains between $3.96\%$ and $6.24\%$ in Models~3, 4, and 5.
The original method achieves a near-zero false positive rate across all scenarios. 
However, as its poor $F_1$ scores reveal, this near-zero rate does not reflect algorithmic precision.
Rather, it is a mathematical byproduct of using overly wide fences that flag almost nothing.
The calibrated approach deliberately trades this artificial conservatism for the ability to identify true functional anomalies.

\begin{table}[H]
\centering
\caption{Comparison of mean false positive rate $p_f$ between the original and calibrated methods across all models in Experiment~1 (standard deviations in parentheses, in \%)}
\label{tab:exp1-pf}
\setlength{\tabcolsep}{4pt}
\renewcommand{\arraystretch}{1.15}
\begin{tabular}{lcccccc}
\toprule
Method & Model 1 & Model 2 & Model 3 & Model 4 & Model 5 & Model 6 \\
\midrule
Original       & 0.03 (0.17) & 0.01 (0.07) & 0.02 (0.14) & 0.02 (0.18) & 0.02 (0.16) & 0.00 (0.00) \\
Calibration    & 6.64 (2.25) & 2.00 (1.68) & 3.96 (2.20) & 6.24 (2.28) & 4.47 (2.00) & 0.02 (0.15) \\
\bottomrule
\end{tabular}
\end{table}

\begin{figure}[H]
\centering
\includegraphics[width=\textwidth,height=0.8\textheight,keepaspectratio]{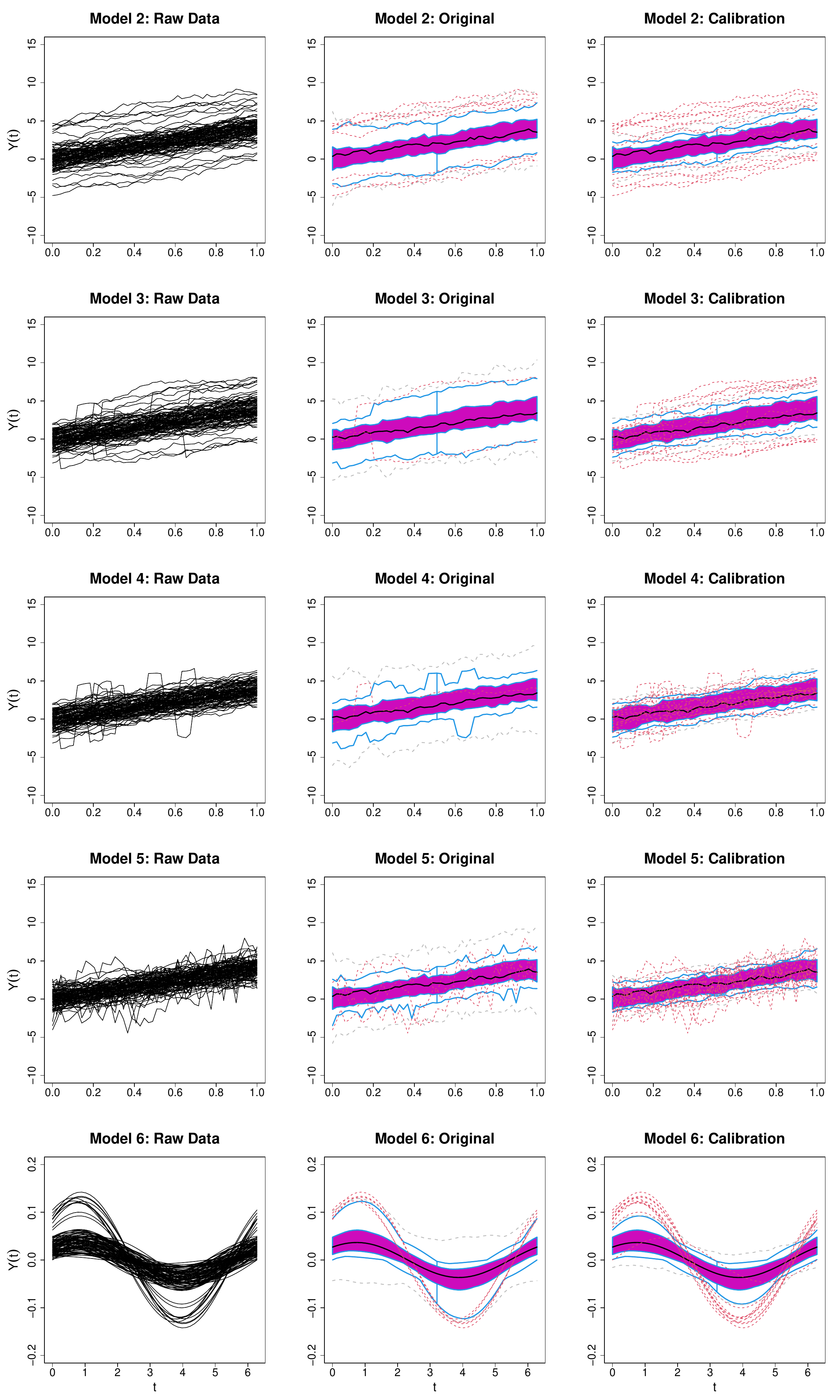}
\caption{Comparison of outlier detection performance across Models~2 through 6. The left column displays the raw curves. The middle column shows the original functional boxplots. The right column presents the Tukey-type calibrated functional boxplots. Across all plots, the gray dashed curves represent the computed fences, the solid blue curves denote the actual non-outlying envelope, and the red dashed curves highlight the flagged outliers.}
\label{fig:exp1-visual}
\end{figure}

As Figure~\ref{fig:exp1-visual} illustrates, these quantitative leaps in detection power stem directly from geometric alignment.
Under the original fixed-$k$ rule, the computed fences (gray dashed curves) remain rigidly wide, separating substantially from the actual non-outlying envelope (solid blue curves).
Consequently, clear magnitude deviations (Models~2--4) and shape distortions (Models~5--6) are easily masked within these inflated boundaries.
In contrast, the calibrated fences dynamically contour the time-varying spread of the data, closely adhering to the true non-outlying envelope.
This precise geometric tracking ensures that sustained, localized, and oscillatory deviations reliably cross the threshold and are correctly flagged as outliers (red dashed curves).

Experiment~1 confirms that quantile calibration recovers the detection power lost by the fixed $k=1.5$ baseline.
However, it also exposes a vulnerability: evaluating unadjusted pointwise boundaries across $p$ time points structurally inflates the curve-level false positive rate on clean data.
To resolve this accumulation of false alarms, Experiment~2 investigates how this statistical behavior evolves with varying $(n,p)$ configurations and introduces the necessity of multiplicity control.

\subsection{Experiment 2: Scalability and Robustness under Multiplicity Control}
\label{subsec-exp2}

Experiment~2 investigates the scalability of the proposed framework by varying the grid size $p$ and the sample size $n$. We still set the parameters to $q=0.1$, $K=4$ and $\ell=0.06$.
We compare the four calibrated variants: Tukey-type, Chauvenet-type, Holm-type, and BH-type.
For the Holm-type and BH-type methods, the nominal error level is set to $\alpha = 0.05$.
We consider two distinct contamination settings to evaluate robustness.
Under the dense contamination setting, the outlier proportion is drawn from $q \sim \mathrm{Unif}(0.1,0.2)$, ensuring a non-negligible fraction of the curves is abnormal.
Under the sparse contamination setting, outliers are rare; their total count is given by $\min(n, 2+X)$, where $X\sim\mathrm{Poisson}(1)$.
Because the findings remain qualitatively consistent across Models~2 through 5, we detail the results for Model~2 here and defer the remaining models to the Supplementary Material.

Increasing the grid resolution $p$ exposes the vulnerability of unadjusted calibrations to pointwise error accumulation.
Tables~\ref{tab:exp2-dense-p_model2} and \ref{tab:exp2-sparse-p_model2} summarize the performance metrics for a fixed sample size $n=100$ over varying $p$.
Because a single pointwise exceedance flags the entire curve, a finer grid structurally inflates the opportunity for false alarms.
In both contamination regimes, the Tukey-type and Chauvenet-type calibrations exhibit an escalating false positive rate $p_f$ as $p$ grows.
While this effect remains mild under dense contamination (Table~\ref{tab:exp2-dense-p_model2}), it severely degrades the $F_1$ score under sparse contamination (Table~\ref{tab:exp2-sparse-p_model2}), where small pointwise errors rapidly accumulate into curve-level false alarms.
For instance, the Tukey-type $p_f$ increases from $3.80\%$ to $6.62\%$ as $p$ grows from 20 to 500, causing its $F_1$ score to plummet to $48.44\%$.
The Holm-type and BH-type calibrations stabilize this behavior by explicitly adjusting for the testing burden of $N=np$ simultaneous comparisons.
However, their impacts on statistical power differ.
The Holm-type calibration imposes strict control and tends to under-detect true outliers. Conversely, the BH-type calibration preserves more of the underlying signal, achieving a superior balance between detection power and false positive control.

\begin{table}[H]
\centering
\caption{Mean $F_1$ score, detection rate $p_c$, and false positive rate $p_f$ for varying grid sizes $p$ under dense contamination (Model~2, $n=100$, standard deviations in parentheses, in \%)}
\label{tab:exp2-dense-p_model2}
\setlength{\tabcolsep}{6pt}
\renewcommand{\arraystretch}{1.08}
\begin{tabular}{lcccc}
\toprule
measure--$p$ & Tukey-type & Chauvenet-type & Holm-type & BH-type \\
\midrule
$F_1$, $p=20$   & 92.12 (8.72) & 91.63 (9.49) & 49.65 (26.49) & 87.37 (19.99) \\
$F_1$, $p=100$  & 91.67 (8.77) & 91.56 (8.68) & 40.04 (25.31) & 87.18 (19.88) \\
$F_1$, $p=500$  & 91.21 (9.50) & 91.64 (9.20) & 31.47 (24.24) & 87.71 (20.12) \\
\midrule
$p_c$, $p=20$   & 92.03 (10.70) & 89.91 (12.29) & 37.22 (24.38) & 84.09 (22.62) \\
$p_c$, $p=100$  & 93.22 (9.35)  & 91.39 (10.62) & 28.36 (21.49) & 85.14 (22.62) \\
$p_c$, $p=500$  & 94.73 (8.70)  & 93.04 (10.26) & 21.49 (19.73) & 87.35 (22.20) \\
\midrule
$p_f$, $p=20$   & 0.83 (1.19) & 0.58 (1.03) & 0.00 (0.00) & 0.41 (0.78) \\
$p_f$, $p=100$  & 1.19 (1.51) & 0.88 (1.24) & 0.00 (0.00) & 0.59 (0.94) \\
$p_f$, $p=500$  & 1.61 (1.85) & 1.12 (1.52) & 0.01 (0.07) & 0.85 (1.28) \\
\bottomrule
\end{tabular}
\end{table}

\begin{table}[H]
\centering
\caption{Mean $F_1$ score, detection rate $p_c$, and false positive rate $p_f$ for varying grid sizes $p$ under sparse contamination (Model~2, $n=100$, standard deviations in parentheses, in \%)}
\label{tab:exp2-sparse-p_model2}
\setlength{\tabcolsep}{6pt}
\renewcommand{\arraystretch}{1.08}
\begin{tabular}{lcccc}
\toprule
measure--$p$ & Tukey-type & Chauvenet-type & Holm-type & BH-type \\
\midrule
$F_1$, $p=20$   & 62.62 (15.54) & 69.60 (16.62) & 80.49 (25.67) & 84.22 (19.24) \\
$F_1$, $p=100$  & 52.87 (15.33) & 59.89 (16.76) & 77.69 (25.49) & 78.41 (19.79) \\
$F_1$, $p=500$  & 48.44 (13.22) & 54.56 (14.68) & 73.04 (27.57) & 77.23 (17.34) \\
\midrule
$p_c$, $p=20$   & 99.42 (4.14) & 98.98 (5.44) & 74.19 (29.17) & 91.32 (20.68) \\
$p_c$, $p=100$  & 99.46 (4.58) & 99.21 (5.76) & 69.66 (29.09) & 93.51 (19.57) \\
$p_c$, $p=500$  & 99.09 (5.48) & 99.09 (5.48) & 64.12 (30.97) & 94.08 (16.91) \\
\midrule
$p_f$, $p=20$   & 3.80 (2.13) & 2.79 (1.83) & 0.04 (0.20) & 0.74 (1.00) \\
$p_f$, $p=100$  & 5.62 (2.34) & 4.26 (2.18) & 0.02 (0.13) & 1.39 (1.33) \\
$p_f$, $p=500$  & 6.62 (2.39) & 5.22 (2.20) & 0.01 (0.07) & 1.59 (1.43) \\
\bottomrule
\end{tabular}
\end{table}

Scaling the sample size $n$ reveals a striking divergence in performance, fundamentally driven by the contamination density.
Tables~\ref{tab:exp2-dense-n_model2} and \ref{tab:exp2-sparse-n_model2} present the metrics for a fixed grid size $p=50$ over varying $n$.
Under dense contamination (Table~\ref{tab:exp2-dense-n_model2}), abnormal curves represent a substantial portion of the sample, making detection power the most critical metric.
Here, the Tukey-type calibration remains highly effective. In contrast, the Chauvenet-type calibration becomes overly conservative as $n$ grows, with its detection rate $p_c$ dropping to $32.61\%$ at $n=5000$.
The Holm-type method loses almost all power because it attempts to strictly control errors over an increasingly massive global grid.

Under sparse contamination (Table~\ref{tab:exp2-sparse-n_model2}), the primary failure mode shifts.
Because the absolute number of clean curves grows proportionally with $n$, false positive flags completely dominate the evaluation metrics unless the tail probability threshold is aggressively scaled.
The Tukey-type calibration perfectly illustrates this vulnerability: although its detection rate remains near $100\%$, its $F_1$ score collapses to a mere $2.36\%$ at $n=5000$ due to the sheer volume of accumulated false alarms.
The Chauvenet-type calibration mitigates this issue by scaling its cutoff with the sample size. However, the BH-type procedure provides the optimal compromise, restricting the false positive rate to a nominal $0.01\%$ while retaining significantly higher detection power than the Holm-type method.

\begin{table}[H]
\centering
\caption{Mean $F_1$ score, detection rate $p_c$, and false positive rate $p_f$ for varying sample sizes $n$ under dense contamination (Model~2, $p=50$, standard deviations in parentheses, in \%)}
\label{tab:exp2-dense-n_model2}
\setlength{\tabcolsep}{6pt}
\renewcommand{\arraystretch}{1.08}
\begin{tabular}{lcccc}
\toprule
measure--$n$ & Tukey-type & Chauvenet-type & Holm-type & BH-type \\
\midrule
$F_1$, $n=50$   & 86.97 (12.17) & 86.37 (12.71) & 59.70 (31.37) & 81.39 (25.67) \\
$F_1$, $n=500$  & 94.48 (2.69)  & 82.73 (8.65)  & 14.84 (12.29) & 91.99 (6.11) \\
$F_1$, $n=5000$ & 94.16 (1.80)  & 47.90 (14.05) & 2.38 (2.61)   & 90.61 (4.50) \\
\midrule
$p_c$, $n=50$   & 91.59 (14.83) & 93.70 (12.41) & 49.74 (32.20) & 82.32 (28.99) \\
$p_c$, $n=500$  & 92.41 (5.22)  & 71.67 (12.24) & 8.54 (7.87)   & 86.87 (9.71) \\
$p_c$, $n=5000$ & 90.76 (4.26)  & 32.61 (12.19) & 1.22 (1.36)   & 83.70 (7.61) \\
\midrule
$p_f$, $n=50$   & 2.17 (2.62) & 2.84 (3.05) & 0.03 (0.27) & 1.28 (1.93) \\
$p_f$, $n=500$  & 0.44 (0.45) & 0.04 (0.10) & 0.00 (0.00) & 0.19 (0.25) \\
$p_f$, $n=5000$ & 0.28 (0.21) & 0.00 (0.00) & 0.00 (0.00) & 0.10 (0.08) \\
\bottomrule
\end{tabular}
\end{table}

Experiment~2 clarifies exactly when multiplicity control is indispensable.
When contamination is dense, an unadjusted marginal approach such as the Tukey-type calibration provides sufficient accuracy.
However, when contamination is sparse, grid-aware error control is absolutely critical for scalability.
Across all configurations, the BH-type calibration emerges as the most stable and robust default choice.

\begin{table}[H]
\centering
\caption{Mean $F_1$ score, detection rate $p_c$, and false positive rate $p_f$ for varying sample sizes $n$ under sparse contamination (Model~2, $p=50$, standard deviations in parentheses, in \%)}
\label{tab:exp2-sparse-n_model2}
\setlength{\tabcolsep}{6pt}
\renewcommand{\arraystretch}{1.08}
\begin{tabular}{lcccc}
\toprule
measure--$n$ & Tukey-type & Chauvenet-type & Holm-type & BH-type \\
\midrule
$F_1$, $n=50$   & 72.20 (16.87) & 65.79 (16.94) & 79.86 (26.50) & 82.17 (22.21) \\
$F_1$, $n=500$  & 19.20 (6.23)  & 56.13 (15.50) & 68.85 (27.35) & 77.19 (22.89) \\
$F_1$, $n=5000$ & 2.36 (0.78)   & 47.26 (15.43) & 43.92 (33.99) & 57.44 (34.59) \\
\midrule
$p_c$, $n=50$   & 98.38 (7.27) & 98.54 (6.91) & 73.87 (30.77) & 91.67 (23.24) \\
$p_c$, $n=500$  & 99.21 (5.76) & 97.15 (10.44) & 58.97 (29.37) & 85.29 (26.08) \\
$p_c$, $n=5000$ & 99.58 (4.24) & 88.06 (19.66) & 34.86 (30.20) & 59.27 (38.24) \\
\midrule
$p_f$, $n=50$   & 4.94 (3.56) & 6.64 (4.04) & 0.06 (0.36) & 1.71 (2.11) \\
$p_f$, $n=500$  & 5.08 (0.88) & 0.95 (0.46) & 0.01 (0.03) & 0.21 (0.27) \\
$p_f$, $n=5000$ & 4.94 (0.25) & 0.11 (0.05) & 0.00 (0.00) & 0.01 (0.02) \\
\bottomrule
\end{tabular}
\end{table}

\section{Real Data Application: Phase-wise Flight Monitoring}
\label{sec-realdata}

We apply the proposed calibration-aware functional boxplots to a flight trajectory dataset of $n=280$ flights from Beijing Capital International Airport to Guangzhou Baiyun International Airport.
Each flight is recorded as a multivariate time series and annotated with an operational phase label (\texttt{FLIGHT\_PHASE}).
We analyze two variables with clear operational meanings: \texttt{ALT\_STDC} (standard pressure altitude) and \texttt{IASC} (indicated airspeed).
Because flight trajectories contain phases with diverse dynamics and varying durations, we focus the analysis on three stable airborne phases: \texttt{CLIMB}, \texttt{CRUISE}, and \texttt{DESCENT}.
We exclude highly procedure-dependent segments, such as \texttt{TAKEOFF} and \texttt{LANDING}, because they contain abrupt maneuvers and lack comparability across different flights.

Within each retained phase, we align the trajectories according to within-phase progress.
For a given flight $i$, let $\{(t_{ij}, y_{ij})\}_{j=1}^{m_i}$ represent the filtered observations.
We map the local time to a standardized progress metric defined as
\[
s_{ij}=\frac{t_{ij}-t_{i1}}{t_{im_i}-t_{i1}}\in[0,1],
\]
and interpolate the data onto a common grid of $p=101$ equally spaced points using linear interpolation.
This procedure yields a phase-specific functional sample $\{X_i(s)\}_{i=1}^n$ for each variable.
Phase-wise analysis maintains the homogeneity of the reference behavior and prevents the mixing of operational dynamic behaviors characterized by fundamentally different mean structures and dispersions.

We apply the original functional boxplot alongside the four proposed calibrated variants (Tukey-type, Chauvenet-type, Holm-type, and BH-type) to the aligned flight data.
Consistent with the simulation studies, we maintain the nominal error level at $\alpha = 0.05$ for the multiple testing adjustments and use extremal depth (ED) for curve ordering.

\begin{figure}[H]
\centering
\includegraphics[width=\textwidth,height=0.88\textheight,keepaspectratio]{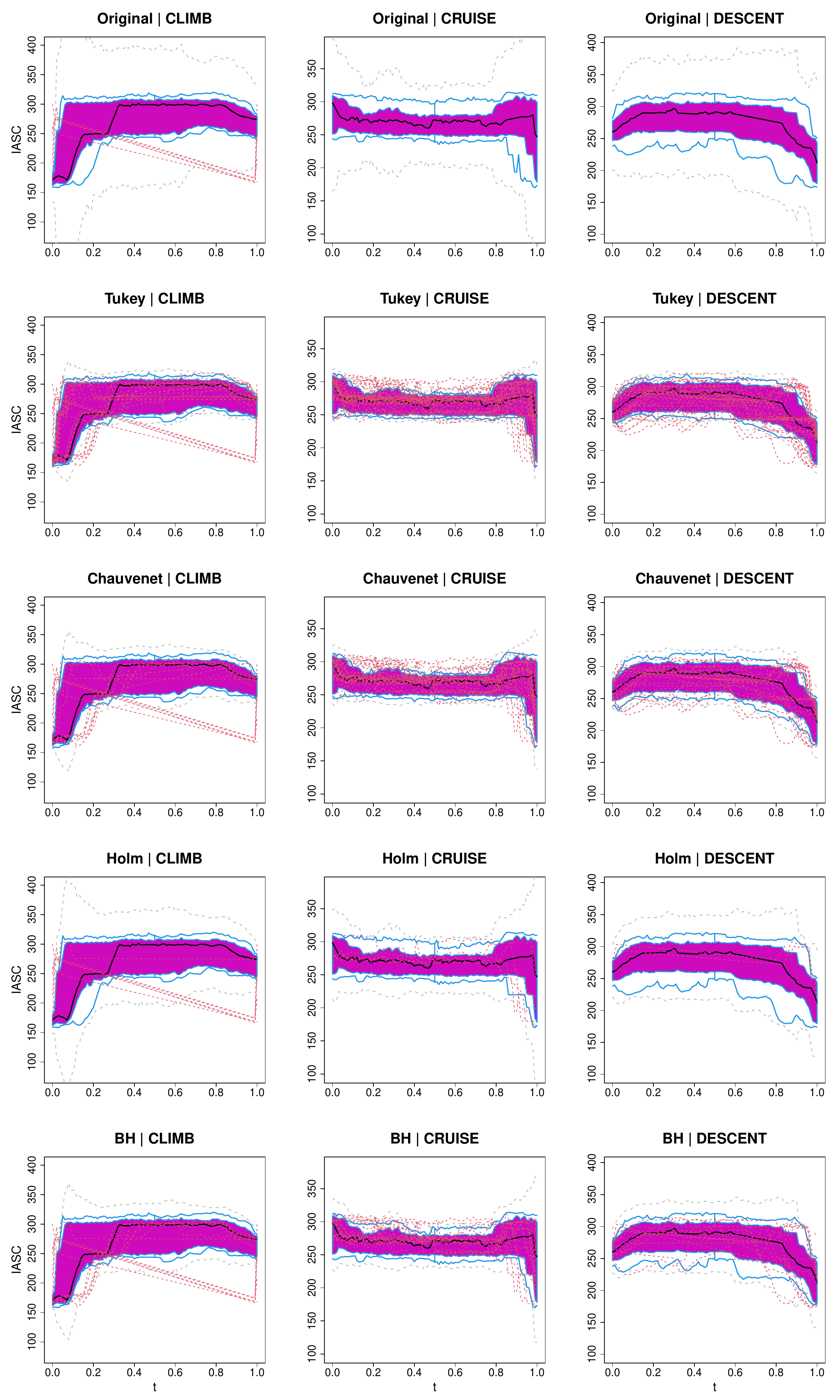}
\caption{Comparison of phase-wise functional boxplots for \texttt{IASC} across 280 flights using extremal depth. The rows correspond to the original, Tukey-type, Chauvenet-type, Holm-type, and BH-type methods, while the columns represent the \texttt{CLIMB}, \texttt{CRUISE}, and \texttt{DESCENT} phases.}
\label{fig:real-iasc-ed}
\end{figure}

\begin{figure}[H]
\centering
\includegraphics[width=\textwidth,height=0.88\textheight,keepaspectratio]{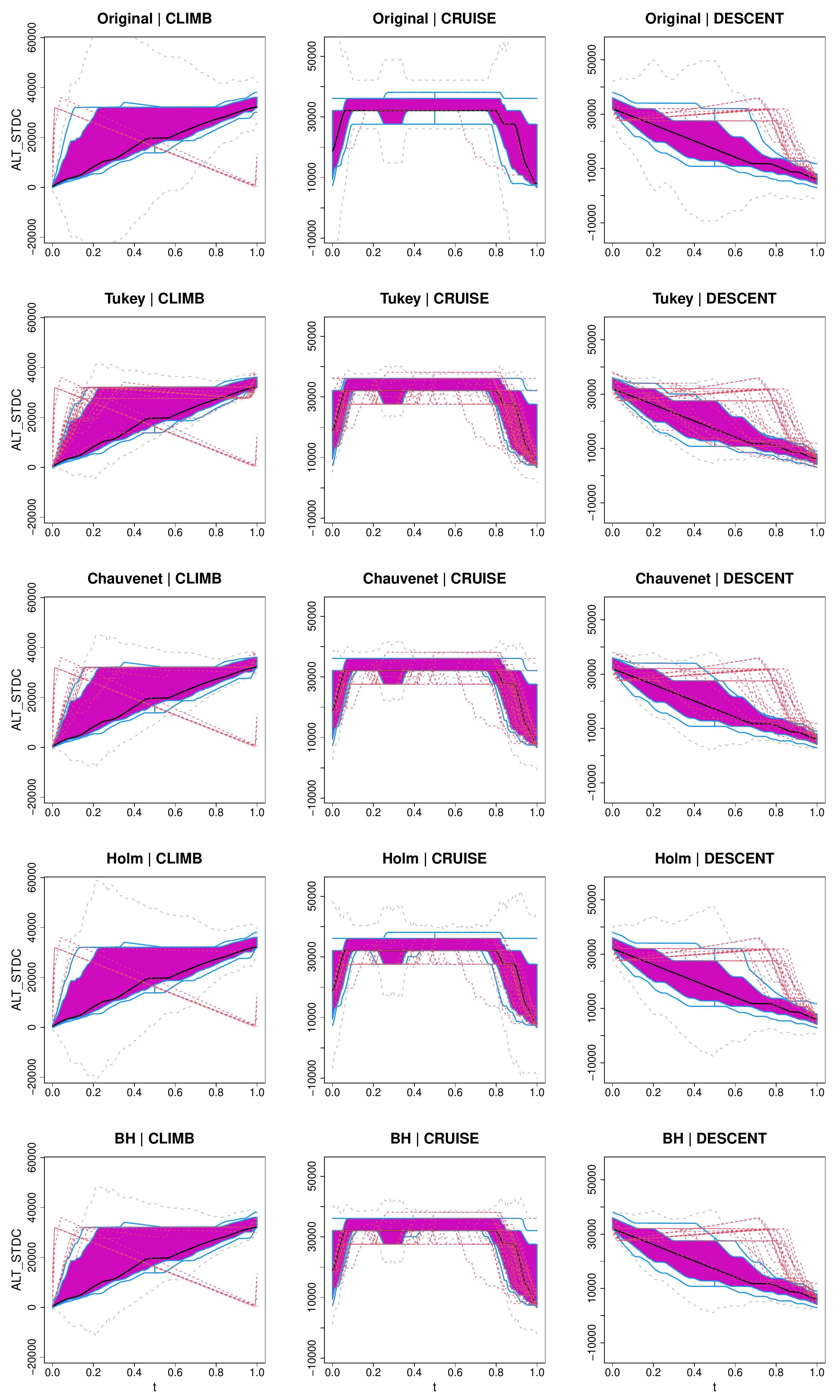}
\caption{Comparison of phase-wise functional boxplots for \texttt{ALT\_STDC} across 280 flights using extremal depth. The rows correspond to the original, Tukey-type, Chauvenet-type, Holm-type, and BH-type methods, while the columns represent the \texttt{CLIMB}, \texttt{CRUISE}, and \texttt{DESCENT} phases.}
\label{fig:real-alt-stdc-ed}
\end{figure}

Figures~\ref{fig:real-iasc-ed} and~\ref{fig:real-alt-stdc-ed} present the phase-wise functional boxplots for \texttt{IASC} and \texttt{ALT\_STDC}, respectively.
In these visualizations, the solid black curve represents the functional median, the magenta shaded band delineates the $50\%$ central region, and the solid blue curves represent the maximal and minimal empirical boundaries of the non-outlying trajectories.
The computed fences are plotted as gray dashed curves, and the flagged outliers are highlighted as red dashed trajectories.
Table~\ref{tab:realdata-outlier-counts} reports the total number of flagged outlier flights categorized by variable, method, and operational phase.

Dynamic adaptation to local dispersion is the primary geometric advantage of the proposed quantile calibration framework.
As Figures~\ref{fig:real-iasc-ed} and~\ref{fig:real-alt-stdc-ed} show, the original fixed-$k$ method frequently generates artificially inflated boundaries that reside far outside the effective domain of typical flight behavior.
This limitation is particularly evident in the \texttt{CRUISE} and \texttt{DESCENT} phases for the indicated airspeed, where the static coefficient fails entirely to track the tight within-phase variation.
In contrast, the fences computed by all four calibrated variants dynamically track the dominant phase trend, closely adhering to the empirical envelope.
This dynamic alignment establishes a precise operational boundary that effectively separates routine flight variability from atypical trajectories, ensuring that flagged flights reflect sustained departures from the median trend rather than isolated pointwise spikes.

\begin{table}[t]
\centering
\caption{Comparison of flagged outlier flight counts categorized by variable, method, and operational phase using extremal depth}
\label{tab:realdata-outlier-counts}
\setlength{\tabcolsep}{6pt}
\renewcommand{\arraystretch}{1.08}
\begin{tabular}{llrrr}
\toprule
Variable & Method & CLIMB & CRUISE & DESCENT \\
\midrule
\multirow{5}{*}{\texttt{ALT\_STDC}}
& Original       & 5  & 2  & 17 \\
& Tukey-type     & 33 & 48 & 35 \\
& Chauvenet-type & 16 & 38 & 26 \\
& Holm-type      & 6  & 25 & 19 \\
& BH-type        & 10 & 37 & 22 \\
\midrule
\multirow{5}{*}{\texttt{IASC}}
& Original       & 5  & 0  & 0 \\
& Tukey-type     & 26 & 45 & 39 \\
& Chauvenet-type & 14 & 34 & 25 \\
& Holm-type      & 6  & 5  & 2 \\
& BH-type        & 12 & 18 & 12 \\
\bottomrule
\end{tabular}
\end{table}

Table~\ref{tab:realdata-outlier-counts} reveals a distinct two-level detection pattern driven by the presence or absence of multiplicity control.
Without grid-level adjustments, the Tukey-type and Chauvenet-type calibrations act as highly sensitive initial screening rules, flagging up to 45 and 48 flights, respectively, during the \texttt{CRUISE} phase.
However, due to the union-intersection nature of the detection rule over a dense grid of $p=101$ evaluation points, weak local exceedances rapidly accumulate into curve-level false alarms under these unadjusted methods.
The application of the Holm-type and BH-type procedures explicitly counters this structural accumulation by imposing grid-level error control.
These multiplicity-adjusted methods retain a refined subset of flagged flights, ensuring that the identified anomalies are supported by rigorous statistical evidence.

Specific flight phases perfectly illustrate the optimal balance achieved by the Benjamini-Hochberg (BH-type) adjustment.
For the indicated airspeed (\texttt{IASC}), the original method identifies literally zero anomalies during the \texttt{CRUISE} and \texttt{DESCENT} phases.
Conversely, the unadjusted Tukey-type calibration flags an excessive volume of trajectories.
The BH-type procedure successfully controls the false discovery rate, robustly isolating 18 extreme deviations in the \texttt{CRUISE} phase and 12 in the \texttt{DESCENT} phase.
Similarly, during the \texttt{CRUISE} phase for standard pressure altitude (\texttt{ALT\_STDC})—where routine deviations typically manifest as prolonged level-offs—the BH-type procedure flags 37 cases.
It tightly tracks the stable altitude plateau and successfully identifies sustained deviations, completely avoiding the permissive and insensitive geometry of the original fixed fences.

The flight data application results empirically corroborate the core methodological findings of the simulation studies.
Quantile calibration fundamentally corrects the geometric distortion of functional fences, while multiplicity adjustment provides the indispensable statistical rigor required to scale outlier detection across dense functional grids.

\section{Conclusion}
\label{sec-conc}

We proposed a unified, quantile-calibrated adaptive fencing framework that resolves the fundamental geometric and statistical limitations of the classical functional boxplot.
Addressing the critical misconception that depth-based ordering inherently aligns with exact pointwise quartiles, our methodology explicitly maps the pointwise empirical quantile levels of the central envelope to a standard normal reference model.
This mapping elegantly translates any desired outlier detection criterion---governed by a target tail probability---into a time-varying coefficient $k(t)$ that dynamically tracks the true data spread.
Furthermore, by framing boundary evaluation as a multiple testing problem over a curve-time grid, the framework seamlessly integrates unadjusted marginal criteria with rigorous multiplicity adjustments.
Extensive empirical evaluations confirm the versatility of this approach: it maximizes detection sensitivity under dense contamination while strictly controlling false discoveries in sparse settings, thereby ensuring algorithmic robustness and scalability as the sample size $n$ and grid resolution $p$ increase.

The current framework operates under certain assumptions that motivate future research.
First, the underlying calibration aligns empirical quantiles with a standard normal reference model.
While practically highly effective, this implicitly assumes symmetric tail behavior, which may be suboptimal for heavily skewed functional processes.
Relaxing this reference model to explore nonparametric or asymmetric heavy-tailed distributional mappings provides an immediate theoretical extension.

Second, the multiple testing adjustment is formulated strictly at the grid level.
Although this strategy successfully curbs the accumulation of pointwise false alarms, it does not perfectly achieve exact finite-sample curve-level error control.
This is because the temporal autocorrelation between adjacent grid points is not explicitly modeled in the penalty term.
A deeper statistical challenge lies in incorporating this temporal dependence directly into the error-control mechanism, potentially shifting the testing paradigm from discrete multiple comparisons to continuous domain excursions.

Finally, generalizing these adaptive fences to multivariate functional data and non-Euclidean manifolds will further expand the capabilities of exploratory functional data analysis.

\section{Supplementary Material}
\label{sec-supplementary}

The practical implementation of the proposed methodology, supporting both baseline calibrations and multiplicity adjustments, is provided in the accompanying \texttt{R} code repository.
The core Quantile-Calibrated Functional Boxplot (QCFB) algorithm is implemented in \texttt{qcfb.R}, which accepts user-specified parameters to construct and visualize the desired calibrated functional boxplots.
The repository includes the complete suite of scripts required to reproduce the empirical evaluations presented in the manuscript:

\begin{itemize}
    \item \texttt{simulation\_tab.R}: Generates the synthetic functional data across all contamination settings and evaluates outlier detection performance. Executing this script automatically outputs the full set of quantitative metrics, including the specific $F_1$, $p_c$, and $p_f$ tables for Models~3, 4, and 5 in Experiment~2.
    \item \texttt{simulation\_fig.R}: Produces the visualizations for the simulation studies, mapping directly to the empirical coverage diagnostics and the comparative functional boxplots.
    \item \texttt{application.R}: Contains the phase-wise alignment and outlier detection pipeline for the real-world flight trajectory dataset.
\end{itemize}

All scripts are designed to execute independently and reproduce the exact tables and figures discussed in this study.

\section{Data Availability Statement}

The simulated datasets analyzed during the current study can be generated and reproduced using the provided source code. The real-world flight trajectory dataset applied in this study are not publicly available due to privacy and confidentiality restrictions. However, these data are available from the corresponding author upon reasonable request and with permission from the relevant data providers.

\section{Declaration of Generative AI Use}

The authors used Google Gemini 3.1 Pro to polish the English language and improve the readability of this manuscript. All research ideas, experimental designs, methodology, and analyses were conceived and conducted entirely by the authors. The authors take full responsibility for the integrity, originality, and accuracy of the content in this manuscript.

  \bibliography{bibliography.bib}

\end{document}